\documentclass[11pt]{article}

\usepackage[margin=1in]{geometry}
\usepackage{amsmath,amssymb,amsthm}
\usepackage{booktabs}
\usepackage{enumitem}
\usepackage[hypertexnames=false]{hyperref}
\usepackage{tikz}
\usetikzlibrary{arrows.meta,positioning,calc}
\usepackage{listings}
\usepackage{xcolor}

\newtheorem{definition}{Definition}
\newtheorem{proposition}{Proposition}
\newtheorem{theorem}{Theorem}

\theoremstyle{remark}
\newtheorem{remark}{Remark}

\title{\textbf{Categorical Semantics of Ingressing Patterns}\\
\large Functorial Interfaces, Cognitive Light Cones, and Structural Free Lunches Across Natural, Synthetic, and Hybrid Embodiments\\[0.5em]
\normalsize Preprint -- Feedback Welcome}

\author{Bogdan Banu\\\texttt{bogdan@banu.be}}
\date{December 2026}

\begin{document}

\maketitle

\begin{abstract}
In \emph{Ingressing Minds}~\cite{levin2026ingressing}, Michael Levin proposes that organisms, synthetic
biobots, and computational systems act as \emph{pointers} through which substrate-independent patterns
ingress into physical history---yielding unselected ``free lunches'' while dissolving organism--machine
boundaries. Yet this framework lacks a formal calculus specifying what pattern space is, how unprogrammed
bodies tap into it, and when free lunches hold versus fail.

We formalize Levin's structural core via Lawvere's functorial semantics, polynomial coalgebras
$\mathbf{Coalg}(\mathbf{Poly})$, typed wiring operads, and bi-temporal epistemic logic: (1)~\emph{pattern
spaces} as wiring specifications generating free traced symmetric monoidal syntax $\mathbf{Syn}(D)$ with
replayable obligations and coalgebraic \emph{eigenforms} $\mathcal{P} = (D, \mathcal{A}, \mathcal{K})$,
proving exact macro-eigenform horizon preservation and a critical contraction-breakdown threshold;
(2)~\emph{embodiments} as traced symmetric monoidal functors $\Phi\colon \mathbf{Syn}(D) \to (\mathcal{S}, \otimes, I, \mathrm{Tr})$
across natural ($\mathcal{S}_{\mathsf{Nat}}$), synthetic ($\mathcal{S}_{\mathsf{Art}}$), and hybrid
($\mathcal{S}_{\mathsf{Hyb}}$) substrates with an axiom-indexed defect profile
$\vec{\delta}_\Phi \in \mathbb{R}_{\ge 0}^{\mathcal{A}}$; (3)~\emph{free lunches vs.\ failure boundaries}
via exact certificate transfer ($\vec{\delta}_\Phi = \vec{0}$) versus bounds for Markov correlation $\rho$,
serial DPI loss $\Delta I$, and readout compression; and (4)~\emph{cognitive light cones} (uniting
bi-temporal epistemic horizons with teleological eigenforms) plus \emph{bottom-up ingression and
polycomputing} via counterfactually compatible $\varepsilon$-fibers $\mathrm{Fib}_\varepsilon(X)$. We
validate these primitives in \texttt{operon-ai} v0.40 under methodological structuralism, reserving
non-physicalist consciousness claims for future work.
\end{abstract}

\section{Introduction}\label{sec:p7-intro}

Michael Levin's treatise \emph{Ingressing Minds: Causal, Non-Physical Patterns In-Form Natural,
Synthetic, and Hybrid Embodiments}~\cite{levin2026ingressing} advances a striking inversion of standard
reductionist thinking across developmental biology and artificial intelligence. Drawing on synthetic
morphology---such as Xenobots and Anthrobots exhibiting coherent anatomical and behavioral competencies
without evolutionary selection for those novel forms---and his earlier TAME framework~\cite{levin2022tame},
Levin argues that:
\begin{enumerate}[leftmargin=*]
\item Structural, mathematical, and goal-directed regularities inhabit a structured, substrate-independent
space of patterns (``Platonic space'').
\item Physical architectures---whether embryos, cellular collectives, synthetic biobots, minimal algorithms,
or engineered AI harnesses---act as \emph{pointers} or \emph{interfaces} through which patterns from that
space ingress into concrete physical history, in a bi-directional interplay between physical configuration
and pattern constraints.
\item Because these patterns carry intrinsic relational and dynamical invariants, compliant embodiments
obtain organizational \emph{free lunches}---including unprogrammed, unselected competencies---without
evolving or hand-coding every behavioral consequence from scratch.
\item Living tissue holds no monopoly on accessing this space: natural, synthetic, and hybrid systems sit
along a continuous spectrum indexed by the spatiotemporal and teleological scale of their \emph{cognitive
light cones} and their capacity for \emph{polycomputing}~\cite{bongard2023polycomputing}.
\end{enumerate}

Despite its conceptual reach, \emph{Ingressing Minds} is formulated in biological and philosophical prose
without a formal mathematical calculus. Four sharp technical questions remain open:
\begin{itemize}[leftmargin=*]
\item \textbf{Q1 (What is the pattern space, and how do target morphologies persist?)} What mathematical
object represents a reusable control or morphogenetic pattern independently of substrate, and when do its
homeostatic attractors survive physical realization?
\item \textbf{Q2 (How do top-down compilation and bottom-up ingression work?)} What makes a concrete
architecture a valid realization of a pattern, and how does an \emph{unprogrammed} assembly (a Xenobot or
minimal algorithm) tap into patterns it was never explicitly designed around?
\item \textbf{Q3 (When does a free lunch hold versus fail?)} When does a structural guarantee transfer
unconditionally across substrates, and what quantitative bounds govern its breakdown when ideal substrate
assumptions fail?
\item \textbf{Q4 (How do epistemic/teleological light cones and polycomputing compose?)} How do sensing
horizons and goal-maintenance basins scale from single components to tissues or multi-agent collectives,
and when can one substrate execute multiple patterns without interference?
\end{itemize}

\paragraph{Our contribution.}
We show that Applied Category Theory---specifically Lawvere's functorial
semantics~\cite{lawvere1963functorial}, polynomial-functor coalgebras
$\mathbf{Coalg}(\mathbf{Poly})$~\cite{spivak2021learners,niu2023polynomial}, operadic wiring
diagrams~\cite{vagner2015algebras}, and the \textsc{ArchAgents} triple
$(G,\mathrm{Know},\Phi)$~\cite{delosriscos2026categorical}---answers Q1--Q4 with full mathematical
precision. First, we formalize pattern specifications $\mathcal{P} = (D, \mathcal{A}, \mathcal{K})$ over
the free traced symmetric monoidal category $\mathbf{Syn}(D)$ and prove a standalone theorem on
\emph{coalgebraic eigenform transfer and critical breakdown} (Theorem~\ref{thm:p7-eigenform}). Second, we
model embodiments via traced symmetric monoidal functors
$\Phi\colon \mathbf{Syn}(D) \to (\mathcal{S}, \otimes, I, \mathrm{Tr})$ equipped with an axiom-indexed
\emph{quantitative defect profile} $\vec{\delta}_\Phi \in \mathbb{R}_{\ge 0}^{\mathcal{A}}$, cleanly
separating Markov fan-out/latent-channel correlation ($\rho$), serial data-processing losses ($\Delta I$),
and readout metric compression without overloading categorical laxators (Theorems~\ref{thm:p7-strict}
and~\ref{thm:p7-lax}). Third, we formalize full cognitive light cones (pairing bi-temporal Kripke
horizons with teleological eigenform basins) and capture both \emph{polycomputing} and \emph{unprogrammed
bottom-up ingression} via counterfactually compatible $\varepsilon$-fibers $\mathrm{Fib}_\varepsilon(X)$
that exclude Putnam--Searle relabeling triviality. Finally, this discipline streamlines bio-inspired AI
engineering (exemplified in \texttt{operon-ai} v0.40) by replacing one-to-one cellular organelle wrappers
with verifiable interface primitives.

\paragraph{Philosophical scope.}
Levin~\cite{levin2026ingressing} links pattern ingression to a stronger metaphysical thesis: non-physicalist
Platonism about phenomenal consciousness across biological and synthetic systems. Here we adopt
\emph{methodological structuralism}---remaining agnostic on qualia so every theorem and software contract
stands on self-contained mathematical and empirical grounds---while mapping in
\S\ref{sec:p7-consciousness-note} the exact formal pressure points reserved for future engagement with
Levin's consciousness claims.

\section{Pattern Space, Syntactic Categories, and Coalgebraic Eigenforms}\label{sec:p7-pattern-space}

To answer \textbf{Q1}, we separate \emph{abstract pattern syntax and invariants} from \emph{concrete
substrate semantics} in the tradition of Lawvere's functorial semantics~\cite{lawvere1963functorial}.

\subsection{Polynomial Interfaces and Resource-Bounded Coalgebras}

An atomic interactive unit---whether a gene regulatory node, a bioelectric cell, an LLM stage, or a
deterministic tool---is typed by a polynomial functor in
$\mathbf{Poly}$~\cite{spivak2021learners,niu2023polynomial}:
\begin{equation}
P(y) \;=\; \sum_{o \in O} y^{I_o},
\end{equation}
where $O$ is the set of observable positions (outputs/readouts) and $I_o$ is the set of admissible input
directions at position $o$. Stateful dynamics are modeled by a coalgebra
$(S, \phi) \in \mathbf{Coalg}(\mathbf{Poly})$ with structure map $\phi\colon S \to P(S)$, equivalently a
readout $\mathrm{readout}\colon S \to O$ and a state update
$\mathrm{update}\colon \sum_{s \in S} I_{\mathrm{readout}(s)} \to S$. Resource-bounded execution enriches
$S \cong L \times \mathcal{R}$ over an ordered commutative monoid $(\mathcal{R}, +, 0, \ge)$ with partial
transitions $\alpha\colon S \to P(S) + \bot$~\cite{nakov2021quantitative}, making metabolic or budget
exhaustion an explicit typed terminal state $\bot$. On fixed port interfaces $(I, O)$ (monomial functors
$O y^I$), Moore coalgebras $(S, \mathrm{readout}\colon S \to O, \mathrm{update}\colon S \times I \to S + \bot)$
(extended strictly on $\bot$) form the morphisms $I \to O$ of a traced symmetric monoidal category
$(\mathbf{OpenCoalg}, \otimes, \mathbf{1}, \mathrm{Tr})$~\cite{vagner2015algebras}, where state-delayed
readout renders feedback trace $\mathrm{Tr}$ total and deadlock-free.

\subsection{Free Traced Symmetric Monoidal Syntax and Pattern Specifications}

Complex architectures compose atomic interfaces inside the typed wiring operad
$\mathbf{WAgent}$~\cite{vagner2015algebras,banu2026motifs}. Given a well-typed wiring diagram
$D = (M, W)$ with module boxes $m \in M$ (each typed $I_m \to O_m$ over port types decorated with data
schemas and integrity labels) and directed wires $w \in W$ carrying optics (Lens, Prism, Traversal) or
representation barriers, let $\mathbf{Syn}(D)$ denote the \emph{free traced symmetric monoidal category}
generated by $D$'s typed port signature and module generators:
\begin{itemize}[leftmargin=*]
\item objects of $\mathbf{Syn}(D)$ are finite lists of typed ports, with monoidal product $\otimes$ given by list concatenation and monoidal unit $I = ()$ (the empty interface);
\item morphisms are generated under serial composition ($\circ$), parallel tensor ($\otimes$), symmetric braiding, and feedback trace ($\mathrm{Tr}$) by the boxes $m \in M$ and wire optics $w \in W$, within which $D$ presents a distinguished composite morphism $[D]\colon I_{\mathrm{ext}} \to O_{\mathrm{ext}}$.
\end{itemize}

\begin{definition}[Pattern Specification]\label{def:p7-pattern-spec}
A \emph{pattern specification} (an object of Pattern Space $\mathcal{P}_{\mathrm{Spec}}$) is a triple
$\mathcal{P} = (D, \mathcal{A}, \mathcal{K})$ consisting of:
\begin{enumerate}[leftmargin=*]
\item a typed wiring diagram $D = (M, W) \in \mathbf{WAgent}$ generating the syntactic category $\mathbf{Syn}(D)$;
\item a finite set $\mathcal{A}$ of \emph{semantic interface axioms} (such as state disjointness across $\otimes$, statistical independence across conjunctive branches, lossless wire transmission, or positive decay rate); and
\item a finite set $\mathcal{K}$ of \emph{invariant obligations}, each encoded as a replayable certificate schema $k = (\tau, \sigma, \mathrm{evds})$~\cite{delosriscos2026categorical,banu2026harness} specifying theorem $\tau$, parameter signature $\sigma$, deterministic proof verifier $\mathrm{evds}$, and required axiom subset $\mathcal{A}(k) \subseteq \mathcal{A}$.
\end{enumerate}
\end{definition}

Under Definition~\ref{def:p7-pattern-spec}, Pattern Space is neither metaphorical nor mystical: it is the
collection of typed symmetric monoidal wiring presentations paired with theorems proved solely from
$(D, \mathcal{A})$ prior to choosing molecules, silicon, or neural weights.

\subsection{Coalgebraic Eigenforms: Macro-Scale Pullback and Breakdown Threshold}

Levin~\cite{levin2022tame,levin2026ingressing} emphasizes that morphogenetic and cognitive patterns define
\emph{target morphologies} or von Foerster \emph{eigenforms}---macro-states actively maintained against
perturbation despite micro-level turnover. Let $T\colon S + \bot \to S + \bot$ (with $T(\bot) := \bot$)
denote the closed-loop step map induced on coalgebra state space $S$ under feedback trace $\mathrm{Tr}$ and
nominal environment inputs.

\begin{definition}[Coalgebraic Eigenform]\label{def:p7-eigenform}
Given closed-loop dynamics $(S, T)$ and a perturbation class $\Delta \subseteq \mathrm{End}(S)$ with
perturbed image $\Delta(E) := \{\delta(s) \mid \delta \in \Delta,\, s \in E\}$, a non-empty subset
$E \subseteq S$ is a \emph{$\Delta$-stable eigenform} with recovery horizon $k \in \mathbb{N}$ if:
(1)~\emph{Invariance:} $T(s) \in E$ for all $s \in E$; and
(2)~\emph{Homeostatic Return:} for every $s_0 \in \Delta(E)$, there exists $t \le k$ such that
$T^t(s_0) \in E \cup \{\bot\}$.
\end{definition}

Instances in \texttt{operon-ai} include schema-refolding loops ($E$: valid typed structures; $\Delta$:
syntactic corruption), auto-inducer quorum gates with decay ($E$: sub-threshold basin under transient
noise), and graph Laplacian morphogen equilibria. Crucially, eigenforms satisfy an exact multiple-realizability
transfer law and a sharp breakdown threshold under substrate perturbation:

\begin{theorem}[Eigenform Pullback and Defect-Driven Breakdown]\label{thm:p7-eigenform}
Let $(S, T)$ possess a $\Delta$-stable eigenform $E \subseteq S$ with horizon $k$, and let $(S_X, T_X)$
(with $T_X(\bot_X) := \bot_X$) be a concrete substrate dynamics equipped with a surjective macro-readout
$\mathrm{get}\colon S_X + \bot_X \twoheadrightarrow S + \bot$ that reflects termination
($\mathrm{get}^{-1}(\{\bot\}) = \{\bot_X\}$). Define the lifted macro-target
$E_X := \mathrm{get}^{-1}(E) \subseteq S_X$ and lifted perturbations
$\Delta_X := \{\delta_X \in \mathrm{End}(S_X) \mid \forall x \in E_X,\, \mathrm{get}(\delta_X(x)) \in \Delta(E)\}$.
\begin{enumerate}[leftmargin=*]
\item \textbf{Exact macro-scale transfer (multiple realizability):} If $\mathrm{get}$ is a coalgebraic
simulation ($\mathrm{get}(T_X(x)) = T(\mathrm{get}(x))$ for all $x \in S_X + \bot_X$), then $E_X$ is a
$\Delta_X$-stable eigenform of $(S_X, T_X)$ with \emph{identical} recovery horizon $k$, invariant under
arbitrary micro-state degeneracy within the fibers $\mathrm{get}^{-1}(s)$.
\item \textbf{Quantitative horizon stretching and critical breakdown:} Suppose $E = V^{-1}(0) \cap S$ is
witnessed by a Lyapunov potential $V\colon S + \bot \to \mathbb{R}_{\ge 0}$ (extended via $V(\bot) := 0$)
satisfying $V(T(s)) \le \max(0, V(s) - \gamma)$ on $S$ with restoration rate $\gamma > 0$ and perturbation
radius $R := \sup_{s \in \Delta(E)} V(s) < \infty$ (nominal horizon $k = \lceil R/\gamma \rceil$). If over
a forward-invariant domain $\Omega_X \subseteq S_X$ ($T_X(\Omega_X) \subseteq \Omega_X \cup \{\bot_X\}$,
$\Delta_X(E_X) \subseteq \Omega_X$), $(S_X, T_X)$ incurs per-step dynamical defect
\[
\delta_{\mathrm{dyn}} \;:=\; \sup_{x \in \Omega_X} \bigl(V(\mathrm{get}(T_X(x))) - V(T(\mathrm{get}(x)))\bigr)_+ \;\ge\; 0,
\]
then: (a)~whenever $\delta_{\mathrm{dyn}} < \gamma$, every $x_0 \in \Delta_X(E_X)$ enters
$E_{X,\delta_{\mathrm{dyn}}} \cup \{\bot_X\}$---where
$E_{X,\delta_{\mathrm{dyn}}} := \{x \in S_X \mid V(\mathrm{get}(x)) \le \delta_{\mathrm{dyn}}\}$---within
stretched horizon
\begin{equation}
k(\delta_{\mathrm{dyn}}) \;\le\; \left\lceil \frac{\max(0,\, R - \delta_{\mathrm{dyn}})}{\gamma - \delta_{\mathrm{dyn}}} \right\rceil
\end{equation}
and remains in $E_{X,\delta_{\mathrm{dyn}}} \cup \{\bot_X\}$ thereafter (recovering $E_X \cup \{\bot_X\}$
at $\delta_{\mathrm{dyn}} = 0$); whereas (b)~at the critical threshold $\delta_{\mathrm{dyn}} \ge \gamma$,
homeostatic contraction fails and realizations with defect $\delta_{\mathrm{dyn}}$ admit trajectories in
$\Delta_X(E_X)$ that fail to return to $E_X$ (remaining bounded away at $\delta_{\mathrm{dyn}} = \gamma$
and diverging unboundedly when $\delta_{\mathrm{dyn}} > \gamma$).
\end{enumerate}
\end{theorem}

\begin{proof}
For (1), induction on $t \ge 0$ gives $\mathrm{get}(T_X^t(x)) = T^t(\mathrm{get}(x))$ for all
$x \in S_X + \bot_X$. If $x \in E_X$, then $\mathrm{get}(T_X(x)) = T(\mathrm{get}(x)) \in E$, so
$T_X(x) \in E_X$. If $x_0 = \delta_X(x)$ with $x \in E_X$ and $\delta_X \in \Delta_X$, then
$s_0 := \mathrm{get}(x_0) \in \Delta(E)$, so $T^t(s_0) \in E \cup \{\bot\}$ for some $t \le k$; since
$\mathrm{get}^{-1}(\{\bot\}) = \{\bot_X\}$, $\mathrm{get}(T_X^t(x_0)) \in E \cup \{\bot\}$ implies
$T_X^t(x_0) \in \mathrm{get}^{-1}(E \cup \{\bot\}) = E_X \cup \{\bot_X\}$.

For (2), if $T_X^t(x_0) = \bot_X$ at some step $t$, absorption $T_X(\bot_X) = \bot_X$ places all subsequent
iterates in $E_{X,\delta_{\mathrm{dyn}}} \cup \{\bot_X\}$. Along non-terminal steps ($T_X^t(x_0) \in \Omega_X$
by forward invariance, so $\mathrm{get}(T_X^t(x_0)) \in S$ by $\bot$-reflection), set
$v_t := V(\mathrm{get}(T_X^t(x_0)))$ with $v_0 \le R$. By definition of $\delta_{\mathrm{dyn}}$ and
contraction of $T$ (including $V(\bot) = 0$ if $T(\mathrm{get}(T_X^t(x_0))) = \bot$),
\[
v_{t+1} \;\le\; V\bigl(T(\mathrm{get}(T_X^t(x_0)))\bigr) + \delta_{\mathrm{dyn}} \;\le\; \max(0,\, v_t - \gamma) + \delta_{\mathrm{dyn}}.
\]
Assume $\delta_{\mathrm{dyn}} < \gamma$. If $v_t \ge \gamma$, then $v_{t+1} \le v_t - (\gamma - \delta_{\mathrm{dyn}})$;
if $v_t \in (\delta_{\mathrm{dyn}}, \gamma)$, then $v_{t+1} \le \delta_{\mathrm{dyn}}$ in one step; and if
$v_t \le \delta_{\mathrm{dyn}}$, then $v_{t+1} \le \max(0, \delta_{\mathrm{dyn}} - \gamma) + \delta_{\mathrm{dyn}} = \delta_{\mathrm{dyn}}$,
establishing positive invariance of $E_{X,\delta_{\mathrm{dyn}}} \cup \{\bot_X\}$. Each non-terminal step
prior to $E_{X,\delta_{\mathrm{dyn}}}$ decreases $v_t$ by at least $\gamma - \delta_{\mathrm{dyn}}$ (or
enters $E_{X,\delta_{\mathrm{dyn}}}$ directly), reaching $v_t \le \delta_{\mathrm{dyn}}$ (or $\bot_X$) in at
most $\lceil \max(0, R - \delta_{\mathrm{dyn}})/(\gamma - \delta_{\mathrm{dyn}}) \rceil$ steps. Conversely,
if $\delta_{\mathrm{dyn}} \ge \gamma$, take $S = S_X = \Omega_X = \mathbb{R}_{\ge 0}$, $\mathrm{get} = \mathrm{id}$,
$V(s) = s$, $T(s) = \max(0, s - \gamma)$, and $T_X(s) = T(s) + \delta_{\mathrm{dyn}}$: for any
$v_0 \ge 0$, $v_1 = \max(0, v_0 - \gamma) + \delta_{\mathrm{dyn}} \ge \delta_{\mathrm{dyn}} \ge \gamma > 0$,
and inductively $v_{t+1} = v_t + (\delta_{\mathrm{dyn}} - \gamma) \ge \gamma > 0$ for all $t \ge 1$
(staying constant at $\delta_{\mathrm{dyn}} = \gamma$ and diverging to $+\infty$ when
$\delta_{\mathrm{dyn}} > \gamma$).
\end{proof}

\section{Embodiments as Realization Functors: Exact Ingression vs.\ Defect Bounds}\label{sec:p7-ingression}

We now answer \textbf{Q2} (top-down semantics) and \textbf{Q3}: what makes a biological tissue, an LLM
agent harness, or a neuro-symbolic composite a well-typed realization of $\mathcal{P}$, and when do
structural ``free lunches'' hold?

\subsection{Traced Symmetric Monoidal Substrates and Defect-Indexed Realizations}

Following Marom et al.~\cite{marom2026category} and Levin~\cite{levin2026ingressing}, we model concrete
execution domains as traced symmetric monoidal categories $(\mathcal{S}, \otimes, I, \mathrm{Tr})$---with
objects as typed interfaces and morphisms as open interactive components---equipped with a traced symmetric
monoidal behavioral functor
$U\colon (\mathcal{S}, \otimes, I, \mathrm{Tr}) \to (\mathbf{OpenCoalg}, \otimes, \mathbf{1}, \mathrm{Tr})$
into open Moore coalgebras~\cite{vagner2015algebras} (enriching updates over Markov
kernels~\cite{fritz2020synthetic} when transitions are stochastic):
\begin{itemize}[leftmargin=*]
\item $(\mathcal{S}_{\mathsf{Nat}}, \otimes, I, \mathrm{Tr})$: biological substrates (gene regulatory
networks, bioelectric cell collectives, organoids, synthetic biobots), where $\otimes$ is parallel
co-culture or concurrent pathway execution, $I$ is the trivial ambient interface, and $\mathrm{Tr}$ is
biochemical/bioelectric feedback;
\item $(\mathcal{S}_{\mathsf{Art}}, \otimes, I, \mathrm{Tr})$: engineered software substrates (Python/LLM
harnesses, LangGraph state graphs, deterministic tool runtimes), where $\otimes$ is concurrent module
execution over product state spaces, $I$ is the unit interface, and $\mathrm{Tr}$ is guarded loop
iteration; and
\item $(\mathcal{S}_{\mathsf{Hyb}}, \otimes, I, \mathrm{Tr})$: hybrid embodiments coupling heterogeneous
carriers (neuro-symbolic loops $\mathrm{Tr}(\mathrm{LLM} \circ \mathrm{REPL})$, human-in-the-loop gates, or
bio-digital closed-loop controllers).
\end{itemize}

\begin{definition}[Functorial Realization and Quantitative Defect Profile]\label{def:p7-realization}
Given a pattern specification $\mathcal{P} = (D, \mathcal{A}, \mathcal{K})$ with generated syntax
$\mathbf{Syn}(D)$ and a traced symmetric monoidal substrate $(\mathcal{S}, \otimes, I, \mathrm{Tr})$, a
\emph{realization} (or \emph{pointer}) of $\mathcal{P}$ in $\mathcal{S}$ is a traced symmetric monoidal
functor
\[
\Phi\colon \mathbf{Syn}(D) \longrightarrow \mathcal{S}
\]
mapping port lists to substrate interfaces, generating boxes $m \in M$ to concrete components $\Phi(m)$,
feedback loops via $\Phi(\mathrm{Tr}(f)) = \mathrm{Tr}(\Phi(f))$, and the composite presentation $[D]$ to
$\Phi([D]) \in \mathcal{S}$ (abbreviated $\Phi(D)$), equipped with an \emph{axiom-indexed defect profile}
\[
\vec{\delta}_\Phi \;=\; \bigl(\delta_a(\Phi)\bigr)_{a \in \mathcal{A}} \;\in\; \mathbb{R}_{\ge 0}^{\mathcal{A}},
\]
where $\delta_a(\Phi) = 0$ iff semantic axiom $a \in \mathcal{A}$ holds identically in $\Phi(D)$. For an
invariant obligation $k \in \mathcal{K}$ invoking $\mathcal{A}(k) \subseteq \mathcal{A}$, let
$\delta_k(\Phi) := \max_{a \in \mathcal{A}(k)} \delta_a(\Phi)$ (with $\max \emptyset := 0$). We say $\Phi$
is \emph{exact (strict) on $k$} if $\delta_k(\Phi) = 0$, and \emph{$\varepsilon$-approximate on $k$} if
$\delta_k(\Phi) \le \varepsilon$.
\end{definition}

\begin{remark}[Categorical Distinction Among Defect Channels]\label{rem:p7-defect-types}
Indexing defects by $a \in \mathcal{A}$ avoids conflating categorically distinct failure mechanisms under a
single ``monoidal laxator'' label while keeping $\Phi$ strictly a traced symmetric monoidal functor:
(i)~\emph{parallel stochastic coupling} ($\delta_{\mathrm{ind}}(\Phi) = |\rho|$) arises in Markov
categories~\cite{fritz2020synthetic} not because $\Phi$ fails monoidality on boxes
($\Phi(m_1 \otimes m_2) = \Phi(m_1) \otimes \Phi(m_2)$ holds strictly), but because feeding a shared input
via comultiplication $\mathrm{copy}_X\colon X \to X \otimes X$ (or conditioning on an unmodeled latent
prior $Z$, such as shared model-family weights) correlates marginal branch failure indicators, since
$\mathrm{copy}_X$ is not natural for stochastic kernels;
(ii)~\emph{serial channel loss} ($\delta_{\mathrm{ser}}(\Phi) = \Delta I$) occurs along ordinary serial
composition $\Phi(g \circ f) = \Phi(g) \circ \Phi(f)$ as a quantitative data-processing slack on wires; and
(iii)~\emph{readout compression} ($\delta_{\mathrm{emb}}(\Phi)$) measures metric distortion of an
individual observation morphism rather than a compositional discrepancy.
\end{remark}

\begin{figure}[t]
\centering
\begin{tikzpicture}[>=Latex]
  \node[draw, rounded corners, align=center, fill=blue!6, minimum width=60mm, minimum height=12mm] (P) at (0, 0)
    {\textbf{Pattern Space} $\mathcal{P}=(D,\mathcal{A},\mathcal{K})$\\{\small Free Traced SMC $\mathbf{Syn}(D)$ + Invariants}};
  \node[draw, rounded corners, align=center, fill=green!6, minimum width=36mm, minimum height=11mm] (Nat) at (-5.0, -2.2)
    {$\mathcal{S}_{\mathsf{Nat}}$\\{\footnotesize GRNs / Biobots $X$}};
  \node[draw, rounded corners, align=center, fill=orange!8, minimum width=36mm, minimum height=11mm] (Art) at (0, -2.2)
    {$\mathcal{S}_{\mathsf{Art}}$\\{\footnotesize LLM Harnesses}};
  \node[draw, rounded corners, align=center, fill=purple!6, minimum width=38mm, minimum height=11mm] (Hyb) at (5.0, -2.2)
    {$\mathcal{S}_{\mathsf{Hyb}}$\\{\footnotesize Neuro-Symbolic / Hybrid}};
  \node[draw, rounded corners, align=center, fill=gray!8, minimum width=48mm, minimum height=9mm] (Target) at (0, -4.1)
    {$\mathcal{S}'_{\mathsf{Art}}$ {\footnotesize (e.g., LangGraph / A2A)}};

  \draw[->] ([xshift=-14mm]P.south) -- node[below right, inner sep=2pt, pos=0.45]{\small $\Phi_{\mathsf{Nat}}$} ([xshift=6mm]Nat.north);
  \draw[->, densely dotted, thick] ([xshift=-6mm]Nat.north) to[out=95, in=180] node[above left, inner sep=3pt, pos=0.52]{\footnotesize $\mathrm{Fib}_\varepsilon(X)$ (bottom-up)} (P.west);
  \draw[->] (P.south) -- node[left, inner sep=2.5pt, pos=0.48]{\small $\Phi_{\mathsf{Art}}$} (Art.north);
  \draw[->] ([xshift=16mm]P.south) -- node[above right, inner sep=2pt, pos=0.48]{\small $\Phi_{\mathsf{Hyb}}$} ([xshift=-4mm]Hyb.north);
  \draw[->] (Art.south) -- node[left, inner sep=2.5pt, pos=0.48]{\small $F$ {\footnotesize (Compiler)}} (Target.north);
  \draw[->, dashed] ([xshift=10mm]P.south) .. controls (2.55, -1.45) and (2.55, -3.05) .. node[right, inner sep=3pt, pos=0.77]{\footnotesize $F \circ \Phi_{\mathsf{Art}}$} ([xshift=14mm]Target.north);
\end{tikzpicture}
\caption{Bi-directional Pattern Ingression and Compiler Portability. Downward functors
$\Phi\colon \mathbf{Syn}(D) \to \mathcal{S}$ compile specifications into substrates (preserved across
strict compilers $F$ via $F \circ \Phi$), while upward ingression fibers $\mathrm{Fib}_\varepsilon(X)$
identify unselected patterns realized by an unprogrammed assembly $X$.}
\label{fig:p7-ingression}
\end{figure}
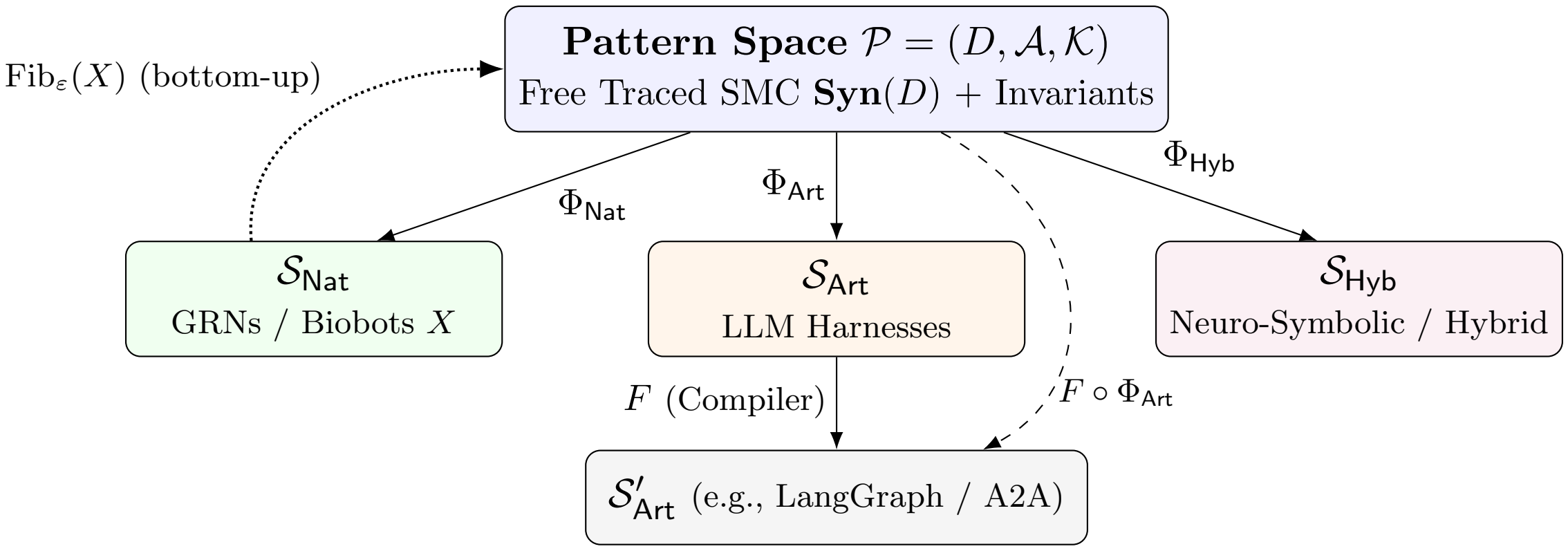

\subsection{Exact Transfer (``Free Lunches'') vs.\ Quantitative Degradation}

\begin{theorem}[Exact Ingression and Compiler Portability]\label{thm:p7-strict}
Let $\mathcal{P} = (D, \mathcal{A}, \mathcal{K})$ be a pattern specification and
$\Phi\colon \mathbf{Syn}(D) \to \mathcal{S}$ a traced symmetric monoidal realization that is exact on
obligation $k = (\tau, \sigma, \mathrm{evds}) \in \mathcal{K}$ ($\delta_k(\Phi) = 0$). Then:
\begin{enumerate}[leftmargin=*]
\item \textbf{Substrate-independent free lunch:} The guarantee $\tau$ holds in $\Phi(D)$ via direct replay
of $\mathrm{evds}(\Phi(\sigma))$ across $\mathcal{S}_{\mathsf{Nat}}$, $\mathcal{S}_{\mathsf{Art}}$, or
$\mathcal{S}_{\mathsf{Hyb}}$ without task-specific parameter search or retraining.
\item \textbf{Functorial portability:} For any traced symmetric monoidal compiler functor
$F\colon \mathcal{S} \to \mathcal{S}'$ that is non-expansive on $\mathcal{A}(k)$
($\delta_a(F \circ \Phi) \le \delta_a(\Phi)$) and preserves $\sigma$, the composite realization
$F \circ \Phi\colon \mathbf{Syn}(D) \to \mathcal{S}'$ is exact on $k$ and replays $\mathrm{evds}$
identically (recovering Proposition~5.1 of~\cite{delosriscos2026categorical}).
\end{enumerate}
\end{theorem}

\begin{proof}
Since $\delta_k(\Phi) = 0$, every axiom $a \in \mathcal{A}(k)$ holds identically in $\Phi(D)$ and the
realized parameters $\Phi(\sigma)$ satisfy the preconditions of the deterministic verifier $\mathrm{evds}$,
producing a valid witness for $\tau$. Under a traced symmetric monoidal functor
$F\colon \mathcal{S} \to \mathcal{S}'$ with $\delta_a(F \circ \Phi) \le \delta_a(\Phi) = 0$, the composite
$F \circ \Phi$ preserves $\otimes$, $I$, and $\mathrm{Tr}$, satisfies $\delta_k(F \circ \Phi) = 0$, and maps
$(F \circ \Phi)(\sigma) = F(\Phi(\sigma))$ to an identical valid witness.
\end{proof}

When noisy physical or LLM substrates violate ideal axioms ($\delta_a(\Phi) > 0$), structural guarantees do
not vanish arbitrarily; instead, they degrade according to explicit quantitative bounds:

\begin{theorem}[Quantitative Defect Degradation]\label{thm:p7-lax}
Let $\Phi\colon \mathbf{Syn}(D) \to \mathcal{S}$ be an approximate realization of $\mathcal{P}$ with
defect profile $\vec{\delta}_\Phi$:
\begin{enumerate}[leftmargin=*]
\item \textbf{Conjunctive Verification ($\delta_{\mathrm{ind}}(\Phi) = |\rho|$):} In a CFFL gate with
generator error rate $p \in (0,1)$ and verifier miss rate $q \in (0,1)$, exact independence ($\rho = 0$)
gives $P(\mathrm{Fail}) = pq$. Under Bernoulli error correlation $\rho$~\cite{knight1986},
\begin{equation}
P(\mathrm{Fail}) \;=\; pq + \rho\sqrt{p(1-p)q(1-q)},
\end{equation}
ranging over the Fr\'echet--Hoeffding interval $[\max(0,p+q-1),\,\min(p,q)]$; for $p=q$, the $p^2$ free
lunch degrades linearly toward $p$ as $\rho \to 1$.
\item \textbf{Sequential Handoffs ($\delta_{\mathrm{ser}}(\Phi) = \max_j \Delta I_j$):} Across $h$ serial
handoffs where wire optic $\mathrm{obs}_b$ compresses sender state $S_a$ relative to task variable $r_j$,
the Markov chain $r_j \to S_a \to \mathrm{obs}_b(S_a)$ obeys
\begin{equation}
\Delta I_j \;:=\; I(S_a; r_j) - I\bigl(\mathrm{obs}_b(S_a); r_j\bigr) \;\ge\; 0,
\end{equation}
with $\Delta I_j > 0$ whenever $\mathrm{obs}_b(S_a)$ is not a sufficient statistic of $S_a$ for $r_j$.
\item \textbf{Novelty-Gated Monitoring ($\delta_{\mathrm{emb}}(\Phi)$):} Let
$\hat{\mathbf{e}}\colon \mathrm{Msg} \to \mathbb{S}^{d-1}$ be a unit-sphere message embedding driving
cosine novelty $N_{\hat{\mathbf{e}}}(m, m') := \tfrac{1}{2}(1 - \langle \hat{\mathbf{e}}(m), \hat{\mathbf{e}}(m')\rangle)$
with stagnation alarm threshold $\tau \in (0, 1)$. For semantically distinct pairs
$\mathcal{D}_\eta \subseteq \mathrm{Msg}^2$ separated at reference scale
$\eta \in (2\sqrt{\tau},\, 2]$ (matching the unit-sphere diameter $\max_{\mathbf{u},\mathbf{v} \in \mathbb{S}^{d-1}} \|\mathbf{u}-\mathbf{v}\|_2 = 2$),
define the compression defect
\[
\delta_{\mathrm{emb}}(\Phi) \;:=\; \sup_{(m,m') \in \mathcal{D}_\eta} \Bigl(1 - \frac{\|\hat{\mathbf{e}}(m) - \hat{\mathbf{e}}(m')\|_2}{\eta}\Bigr)_+ \;\in\; [0, 1].
\]
Then $\inf_{(m,m') \in \mathcal{D}_\eta} N_{\hat{\mathbf{e}}}(m, m') \ge \tfrac{\eta^2}{4}\bigl(1 - \delta_{\mathrm{emb}}(\Phi)\bigr)^2$,
and any pair compressed beyond $\delta > 1 - 2\sqrt{\tau}/\eta$ yields $N_{\hat{\mathbf{e}}}(m, m') < \tau$,
triggering false stagnation alarms on genuine progress.
\end{enumerate}
\end{theorem}

\begin{proof}
Part~(1) follows from $\mathbb{E}[XY] = \mathbb{E}[X]\mathbb{E}[Y] + \mathrm{Cov}(X,Y)$ for
$X = \mathbf{1}_{E_{\mathrm{gen}}}$, $Y = \mathbf{1}_{M_{\mathrm{ver}}}$, with feasible $\rho$ bounded by
Fr\'echet--Hoeffding inequalities $\max(0,p+q-1) \le \mathbb{E}[XY] \le \min(p,q)$. Part~(2) is the Data
Processing Inequality applied to $r_j \to S_a \to \mathrm{obs}_b(S_a)$, with equality iff $r_j \perp S_a \mid \mathrm{obs}_b(S_a)$.
For Part~(3), since $\|\mathbf{u}\|_2 = \|\mathbf{v}\|_2 = 1$ on $\mathbb{S}^{d-1}$,
$\|\mathbf{u} - \mathbf{v}\|_2^2 = 2 - 2\langle \mathbf{u}, \mathbf{v}\rangle = 4 N_{\hat{\mathbf{e}}}(m, m')$.
By definition of $\delta_{\mathrm{emb}}(\Phi)$, every $(m, m') \in \mathcal{D}_\eta$ satisfies
$\|\hat{\mathbf{e}}(m) - \hat{\mathbf{e}}(m')\|_2 \ge \eta(1 - \delta_{\mathrm{emb}}(\Phi))$, giving
$N_{\hat{\mathbf{e}}}(m, m') \ge \tfrac{\eta^2}{4}(1 - \delta_{\mathrm{emb}}(\Phi))^2$; conversely, if
$\|\hat{\mathbf{e}}(m) - \hat{\mathbf{e}}(m')\|_2 = \eta(1 - \delta)$ with $\delta > 1 - 2\sqrt{\tau}/\eta$,
then $N_{\hat{\mathbf{e}}}(m, m') = \tfrac{\eta^2}{4}(1 - \delta)^2 < \tau$.
\end{proof}

\begin{remark}[Dissolving the Free-Lunch Controversy]
Theorems~\ref{thm:p7-strict} and~\ref{thm:p7-lax} render ``Platonic free lunches'' empirically falsifiable:
deterministic interface invariants ($\delta_k(\Phi) = 0$) transfer intact across biology, software, and
compilers, whereas statistical or representational motifs degrade continuously with
$\vec{\delta}_\Phi$---matching the empirical collapse of stagnation monitors when semantic embeddings
are replaced by hash mocks~\cite{banu2026benchmarks}.
\end{remark}

\section{Cognitive Light Cones, Multiscale Scaling, and Bottom-Up Ingression}\label{sec:p7-lightcones}

We now answer \textbf{Q2} (bottom-up ingression in unprogrammed substrates) and \textbf{Q4} (multiscale
light cones and polycomputing) within the same coalgebraic and functorial framework.

\subsection{Uniting Epistemic and Teleological Light Cones}

In TAME~\cite{levin2022tame} and \emph{Ingressing Minds}~\cite{levin2026ingressing}, an agent's cognitive
light cone spans \emph{both} its spatiotemporal informational horizon (sensing and memory) and its forward
teleological horizon (the scale of goal states it actively works to maintain). Combining bi-temporal memory
substrates~\cite{snodgrass2000temporal} (tracking valid time $t_v$ and record time $t_r$) with
Definition~\ref{def:p7-eigenform} captures both halves explicitly:

\begin{definition}[Bi-Temporal Epistemic and Full Cognitive Light Cone]\label{def:p7-lightcone}
Let $D = (M, W)$ be a wiring diagram over totally ordered time $\mathcal{T} = (\mathbb{R}_{\ge 0}, \le)$.
For module $i \in M$, its optic-filtered observation map
$\mathrm{obs}_i(s) = (\mathrm{optic}_w(\pi_w(s)))_{w \in W_{\to i}}$ induces Kripke indistinguishability
$s \sim_i s' \iff \mathrm{obs}_i(s) = \mathrm{obs}_i(s')$~\cite{fagin1995reasoning}.
\begin{enumerate}[leftmargin=*]
\item \textbf{Epistemic horizon:} Given valid-time window $V_i \subseteq \mathcal{T}$ and record cutoff
$t_r \in \mathcal{T}$, agent~$i$'s epistemic cone is
$\mathrm{LC}_i^{\mathrm{ep}}(V_i, t_r) := (\mathrm{obs}_i, \sim_i^{(V_i, t_r)})$, where
$K_i^{(V_i, t_r)}(\varphi)$ holds iff $\varphi$ holds across all states agreeing on input wires and on
facts active at record time $t_r$ whose valid interval intersects $V_i$.
\item \textbf{Full teleological cognitive light cone:} When module (or sub-diagram) $i$ implements closed-loop
coalgebraic dynamics with $\Delta_i$-stable eigenform $E_i$ and recovery horizon $k_i$
(Definition~\ref{def:p7-eigenform}), its \emph{full cognitive light cone} is the pair
\begin{equation}
\mathbf{LC}_i \;=\; \Bigl(\mathrm{LC}_i^{\mathrm{ep}}(V_i, t_r),\; \mathrm{LC}_i^{\mathrm{tel}}(E_i, \Delta_i, k_i)\Bigr),
\end{equation}
coupling spatiotemporal sensing/memory reach with active homeostatic goal-maintenance scale.
\end{enumerate}
\end{definition}

Separating $t_v$ from $t_r$ guarantees exact historical belief reconstruction when retrospective
corrections arrive, while $\mathrm{LC}_i^{\mathrm{tel}}$ distinguishes passive observers ($k_i = 0$,
$\Delta_i = \{\mathrm{id}\}$) from homeostatic agents that actively counter perturbations up to radius $R$
over horizon $k_i$ (Theorem~\ref{thm:p7-eigenform}).

\subsection{Light-Cone Scaling Calculus and Multiscale Coarse-Graining}

Operadic composition determines how individual cones scale into collectives and tissues~\cite{banu2026motifs}:

\begin{proposition}[Light-Cone Scaling Calculus]\label{prop:p7-lightcone-calc}
Let $G = \{1, \dots, n\}$ be agents with cones $\mathrm{LC}_i^{\mathrm{ep}}$, individual failure rates
$e_i \in (0, 1]$ ($e_* := \max_i e_i$), and subtask latencies $c_i > 0$:
\begin{enumerate}[leftmargin=*]
\item \textbf{Uncoordinated parallel composition ($\otimes$):} Pooling agents refines distributed knowledge
to $\sim_D = \bigcap_{i \in G} \sim_i$, but individual cones remain uncoupled; if system failure occurs
upon any unchecked branch failure $\bigcup_{i=1}^n \mathcal{E}_i$, worst-case error amplification
$A_{\otimes} := P(\bigcup_i \mathcal{E}_i)/e_*$ satisfies $A_{\otimes} \le n$ (tight up to $O(n^2 e_*)$ for
independent rare errors).
\item \textbf{Centralized hub aggregation ($\circ$):} Wiring $(o_1, \dots, o_n)$ into an aggregator hub
with per-branch error-detection probability $d \in [0, 1]$, dispatch cost $c_{\mathrm{assign}}$, and
synthesis cost $c_{\mathrm{agg}}$ yields pooled-output knowledge at the hub, suppresses error amplification
to $A_{\circ} \le n(1 - d)$, and achieves critical-path speedup
$S = (\sum_{i=1}^n c_i) / (\max_i c_i + c_{\mathrm{assign}} + c_{\mathrm{agg}})$ on epistemically
independent subtasks.
\item \textbf{Tool fragmentation tax:} Partitioning $t$ tools disjointly across $n \ge 2$ agents ($t/n$
tools per agent) without a shared directory replaces $O(t)$ local lookup by up to
$t(1 - 1/n)(n - 1) = \Theta(t \cdot n)$ peer queries to resolve second-order capability knowledge
$\bigvee_{j \in G} K_i(K_j(\mathrm{has}(\mathrm{tool}_m)))$.
\item \textbf{Multiscale tissue coarse-graining:} Encapsulating sub-diagram $D_{\mathrm{sub}}$ inside a
tissue boundary $B$ with external ports $(I_B, O_B)$ and capability ceiling $C_B$ induces a quotient box
$M_B$ whose external epistemic cone factors strictly through $(I_B, O_B)$ with capabilities bounded by
$C_B$.
\end{enumerate}
\end{proposition}

\begin{proof}
(1)~By the union bound, $P(\bigcup_{i=1}^n \mathcal{E}_i) \le \sum_{i=1}^n e_i \le n e_*$; when independent
branches share rate $e_*$, $1 - (1 - e_*)^n = n e_* - O(n^2 e_*^2)$.
(2)~With hub detection rate $d$, branch $i$'s undetected failure has probability $e_i(1-d)$, so the union
bound gives $P(\mathcal{E}_{\mathrm{hub}}) \le \sum_{i=1}^n e_i(1-d) \le n(1-d)e_*$. Serial execution takes
$\sum_{i=1}^n c_i$, whereas concurrent workers gated by dispatch $c_{\mathrm{assign}}$ and synthesis
$c_{\mathrm{agg}}$ complete in $\max_i c_i + c_{\mathrm{assign}} + c_{\mathrm{agg}}$ (qualitatively
matching the 180-configuration empirical study of Kim et al.~\cite{kim2025scaling}; see also~\cite{banu2026motifs}).
(3)~Agent $i$ directly observes only its local $t/n$ tools; locating the remaining $t(1 - 1/n)$ tools across
$n-1$ peers without broadcast indexing requires up to $(n-1)$ point-to-point queries per non-local tool in
the worst case, totaling $t(1 - 1/n)(n - 1) = \Theta(t \cdot n)$ messages.
(4)~Operadic substitution of $D_{\mathrm{sub}}$ into $M_B \in \mathbf{WAgent}$ restricts all external wires
to $(I_B, O_B)$ and intersects internal capability grants with $C_B$.
\end{proof}

\subsection{Ingression Fibers: Unprogrammed Bottom-Up Competencies and Polycomputing}

Finally, we resolve the central conceptual tension between engineering specification and Levin's
\emph{bottom-up ingression}~\cite{levin2026ingressing,bongard2023polycomputing}. Why do Xenobots,
Anthrobots, or minimal sorting loops exhibit coherent goal-directed competencies they were never explicitly
evolved or programmed for? Because ingression is the \emph{inverse problem} to compilation:

\begin{definition}[Counterfactually Compatible Ingression and Polycomputing Fiber]\label{def:p7-polycomputing}
Let $X \in \mathcal{S}$ be a concrete substrate assembly with state space $S_X$, closed-loop dynamics
$T_X\colon S_X + \bot_X \to S_X + \bot_X$, forward-invariant counterfactual state/perturbation domain
$\Omega_X \subseteq S_X$ ($T_X(\Omega_X) \subseteq \Omega_X \cup \{\bot_X\}$, containing $\Delta_X(E_X)$
whenever an eigenform is specified), and defect tolerance $\varepsilon \ge 0$. Its
\emph{$\varepsilon$-ingression fiber} is
\begin{equation}
\mathrm{Fib}_\varepsilon(X) \;=\; \Bigl\{ (\mathcal{P}_r, \Phi_r, \ell_r) \;\Big|\;
\max_{a \in \mathcal{A}_r} \delta_a(\Phi_r) \le \varepsilon \;\text{ and }\;
\delta_{\mathrm{sim}}(\ell_r; \Omega_X) \le \varepsilon \Bigr\},
\end{equation}
where $\ell_r = (\mathrm{get}_r, \mathrm{put}_r)\colon S_X + \bot_X \twoheadrightarrow S_r + \bot$ is a
surjective, $\bot$-reflecting coalgebraic lens into $S_r := S_{\Phi_r(D_r)}$ (with
$\mathrm{get}_r(\Omega_X) = S_r$ and pattern dynamics $T_r := T_{\Phi_r(D_r)}$) satisfying uniform
counterfactual simulation
\[
\delta_{\mathrm{sim}}(\ell_r; \Omega_X) \;:=\; \sup_{x \in \Omega_X} d_r\Bigl(\mathrm{get}_r\bigl(T_X(x)\bigr),\; T_r\bigl(\mathrm{get}_r(x)\bigr)\Bigr) \;\le\; \varepsilon,
\]
with $d_r$ denoting the discrete metric at $\varepsilon = 0$ (exact coalgebra simulation) or the two-sided
Lyapunov discrepancy $|V_r(\cdot) - V_r(\cdot)|$ for $\varepsilon > 0$ (since $(u - v)_+ \le |u - v|$, this
implies $\delta_{\mathrm{dyn}} \le \delta_{\mathrm{sim}}(\ell_r; \Omega_X) \le \varepsilon$, so
Theorem~\ref{thm:p7-eigenform}(2) applies directly whenever $\varepsilon < \gamma_r$).
\end{definition}

\begin{remark}[Excluding Putnam--Searle and Constant-Map Triviality]\label{rem:p7-putnam-searle}
A classic objection in philosophy of computation holds that any sufficiently rich physical medium trivially
``implements'' every finite automaton if arbitrary post-hoc state relabelings along a single historical
trajectory are permitted~\cite{putnam1988representation,searle1992rediscovery}. Requiring surjectivity
$\mathrm{get}_r(\Omega_X) = S_r$ rules out degenerate collapse onto a single fixed point, while requiring
$\delta_{\mathrm{sim}}(\ell_r; \Omega_X) \le \varepsilon$ uniformly across off-trajectory counterfactual
states and physical perturbations $\Delta_X(E_X) \subseteq \Omega_X$ blocks relabeling triviality: $X$
belongs to $\mathcal{P}_r$'s realization class only if counterfactual interventions on $X$ induce the same
state-restoration transitions as $T_r$---directly mirroring perturbation assays in synthetic
morphology~\cite{levin2022tame,levin2026ingressing}.
\end{remark}

Definition~\ref{def:p7-polycomputing} unifies three core phenomena in \emph{Ingressing Minds} without
adding ad-hoc primitives:
\begin{itemize}[leftmargin=*]
\item \textbf{Top-down compilation vs.\ bottom-up ingression:} Engineering fixes $\mathcal{P}$ and builds
$X$ so $(\mathcal{P}, \Phi, \mathrm{id}) \in \mathrm{Fib}_\varepsilon(X)$. Conversely, when cells or
minimal rules self-assemble into a novel body $X \in \mathcal{S}$ with no prior selection for $\mathcal{P}$,
any pattern $(\mathcal{P}, \Phi, \ell) \in \mathrm{Fib}_\varepsilon(X)$ that $X$'s physics happens to
satisfy automatically confers $\mathcal{P}$'s invariants (Theorems~\ref{thm:p7-strict}--\ref{thm:p7-lax})
and macro-eigenforms $\mathrm{get}_\ell^{-1}(E)$ (Theorem~\ref{thm:p7-eigenform}) onto $X$---formalizing
unselected ``free-lunch'' competencies.
\item \textbf{Bi-directional pointer--pattern coupling:} Although each functor $\Phi\colon \mathbf{Syn}(D) \to \mathcal{S}$
maps syntax to substrate, the coupled pair $(X, \mathrm{Fib}_\varepsilon(X))$ interacts bi-directionally:
(i)~\emph{upward pointer shift}---physical assembly, bioelectric modulation, or prompt/tool editing mutates
$X \mapsto X'$, re-indexing which patterns inhabit $\mathrm{Fib}_\varepsilon(X')$; and
(ii)~\emph{downward trajectory constraint}---every $(\mathcal{P}, \Phi, \ell) \in \mathrm{Fib}_\varepsilon(X)$
confines $X$'s reachable macro-trajectories to the pulled-back homeostatic tube $E_{X,\varepsilon}$
(Theorem~\ref{thm:p7-eigenform}).
\item \textbf{Non-interfering polycomputing:} Multiple patterns in $\mathrm{Fib}_\varepsilon(X)$ coexist on
one physical carrier $X$ whenever their lenses commute:
\end{itemize}

\begin{proposition}[Non-Interfering Polycomputing]\label{prop:p7-poly-noninterference}
Two realizations $(\mathcal{P}_1, \Phi_1, \ell_1)$ and $(\mathcal{P}_2, \Phi_2, \ell_2)$ in
$\mathrm{Fib}_\varepsilon(X)$ execute without mutual interference whenever their lenses satisfy
$\mathrm{get}_1(\mathrm{put}_2(s, v_2)) = \mathrm{get}_1(s)$ and
$\mathrm{get}_2(\mathrm{put}_1(s, v_1)) = \mathrm{get}_2(s)$ for all reachable $s \in S_X$ and admissible
updates $v_1, v_2$.
\end{proposition}

\begin{proof}
Cross-lens put--get commutativity ensures updates via $\Phi_2$ leave $\mathrm{get}_1$ invariant (and vice
versa), so the induced dynamics on $(\mathrm{get}_1(S_X), \mathrm{get}_2(S_X))$ factor observationally as
$[\![ \mathcal{P}_1 ]\!] \times [\![ \mathcal{P}_2 ]\!]$ (identically at $\varepsilon = 0$, and up to each
factor's $\varepsilon$-simulation bound for $\varepsilon > 0$), preserving each pattern's certificate and
eigenform bounds independently.
\end{proof}

\section{Executable Realization and Empirical Boundary Conditions}\label{sec:p7-impl}

If patterns are executable typed interfaces rather than loose metaphors, a bio-inspired software framework
should enforce that boundary in its own architecture.

\subsection{Interface Minimalism Over Organelle Biomimicry}

A recurring pitfall in biologically inspired AI frameworks is \emph{anatomical roleplay}: wrapping standard
software utilities in one-to-one cellular terminology (naming prompt templates ``ribosomes,'' exception
handlers ``lysosomes,'' or loop counters ``telomeres''). Functorial semantics provides a principled pruning
criterion for any bio-inspired library: an abstraction earns a place in the core surface if and only if it
defines a Pattern Space presentation $\mathcal{P}$, a realization or compiler functor $\Phi$, a replayable
certificate/eigenform verifier, or a light-cone/fiber projection.

Applying this criterion in our reference implementation (\texttt{operon-ai} v0.40, refactoring an earlier
240-export surface~\cite{banu2026motifs} into five layers: \texttt{core}, \texttt{memory}, \texttt{motifs},
\texttt{runtime}, and \texttt{adapters}) makes Definitions~\ref{def:p7-pattern-spec},
\ref{def:p7-realization}, and~\ref{def:p7-lightcone} directly executable. Listing~1 builds a three-module
CFFL review topology (\texttt{generator}, \texttt{reviewer}, and conjunctive sink \texttt{gate}) and
separates exact deterministic certificate replay (\texttt{priority\_gating}, replayed from an
\texttt{ATP\_Store} state machine before statistical measurement) from an empirically measured correlation
defect $\hat{\rho}$ computed over paired evaluation traces:

\begin{lstlisting}[caption={Exact certificate replay vs.\ trace-measured CFFL correlation defect in \texttt{operon-ai} v0.40.}]
from operon_ai import (
    PatternSpec, Realization, CognitiveLightCone,
    WiringDiagram, ModuleSpec, PortType, DataType, ATP_Store,
)

# 1. Three-node CFFL pattern P = (D, A, K) with conjunctive gate sink
txt, js = PortType(DataType.TEXT), PortType(DataType.JSON)
diagram = WiringDiagram()
diagram.add_module(ModuleSpec("generator", outputs={"draft": txt}))
diagram.add_module(ModuleSpec("reviewer", inputs={"draft": txt}, outputs={"ok": js}))
diagram.add_module(ModuleSpec("gate", inputs={"draft": txt, "ok": js}))
diagram.connect("generator", "draft", "reviewer", "draft")
diagram.connect("generator", "draft", "gate", "draft")
diagram.connect("reviewer", "ok", "gate", "ok")

pattern = PatternSpec(
    name="conjunctive_review_gate", diagram=diagram,
    obligations=("priority_gating",), axioms=("independent_verifier",),
)

# 2. Replay deterministic ATP_Store proof (unmeasured statistical axioms default to 0)
budget = ATP_Store(budget=100, silent=True)
realization = Realization(
    pattern=pattern, substrate_kind="hybrid", certificates=(budget.certify(),),
    bindings={"generator": "llm:gemma", "reviewer": "llm:critic", "gate": "det:and"},
)
nominal = realization.verify_ingression()  # deterministic check; measure axioms below
assert nominal.strict and nominal.all_certificates_hold

# 3. Supply trace-measured Bernoulli correlation rho_hat = 0.375 on shared model family
gen_err  = [1, 0, 1, 0, 0, 0, 0, 0, 0, 0]  # p_hat = 0.20
rev_miss = [1, 0, 0, 1, 0, 0, 0, 0, 0, 0]  # q_hat = 0.20, joint = 0.10
n = len(gen_err)
p_hat, q_hat = sum(gen_err) / n, sum(rev_miss) / n
joint = sum(g and r for g, r in zip(gen_err, rev_miss)) / n
rho_hat = (joint - p_hat * q_hat) / ((p_hat * (1 - p_hat) * q_hat * (1 - q_hat)) ** 0.5)

defects = {"verifier_correlation_rho": rho_hat}
measured = realization.verify_ingression(lax_defects=defects)
assert not measured.strict and measured.all_certificates_hold
assert round(measured.effective_cffl_failure(p_hat, q_hat), 4) == 0.10  # > p*q = 0.04

# 4. Epistemic light cone for conjunctive gate (observes both generator and reviewer)
cone = CognitiveLightCone.from_diagram(diagram, "gate")
assert cone.spatial_width == 2
\end{lstlisting}

\subsection{Empirical Calibration of Exact vs.\ Defect-Bounded Regimes}

Table~\ref{tab:p7-empirical} maps multi-million-trial comparative benchmarks~\cite{banu2026benchmarks,banu2026harness}
and Kim et al.'s 180-configuration multi-agent scaling study~\cite{kim2025scaling} onto
Theorems~\ref{thm:p7-eigenform}--\ref{thm:p7-lax}.

\begin{table}[h]
\centering
\small
\setlength{\tabcolsep}{4pt}
\begin{tabular}{@{}p{0.25\linewidth}p{0.17\linewidth}p{0.27\linewidth}p{0.25\linewidth}@{}}
\toprule
\textbf{Pattern / Phenomenon} & \textbf{Defect Regime} & \textbf{Empirical Observation} & \textbf{Categorical Mechanism} \\
\midrule
Metabolic Priority Gating~\cite{banu2026benchmarks} & Exact ($\delta_k=0$) & 100\% critical-op service vs.\ 39.8\% flat counter ($p<0.001$) & Deterministic state-machine invariant transfers intact \\
State-Integrity Gate~\cite{banu2026benchmarks} & Exact ($\delta_k=0$) & 100\% corruption detection/recovery on Gemma~4 27B & Checksum eigenform $E_X$ independent of model weights \\
Quorum w/ Decay~\cite{banu2026benchmarks} & Eigenform ($\delta_{\mathrm{dyn}} < \gamma$) & 0\% FPR, 71--87\% TPR at 40\% agent compromise & Decay contraction rate $\gamma$ absorbs sub-threshold noise \\
Compiler Portability~\cite{banu2026harness} & Exact ($F \circ \Phi$) & 100\% certificate replay across 5 targets (incl.\ LangGraph) & Non-expansive $F$ preserves $\delta_k(F\circ\Phi) = 0$ \\
Stagnation Monitor~\cite{banu2026benchmarks} & Readout ($\delta_{\mathrm{emb}} > 0$) & 96\% discrimination w/ MiniLM; collapses w/ hash mock & Unit-sphere compression bound $\tfrac{\eta^2}{4}(1-\delta_{\mathrm{emb}})^2$ \\
Conjunctive Verifier~\cite{knight1986} & Coupling ($\rho > 0$) & Same-family critic loses $p^2$ gain toward $p$ & Markov covariance defect $\rho\sqrt{p(1-p)q(1-q)}$ \\
Sequential Multi-Agent~\cite{kim2025scaling} & Serial ($\Delta I > 0$) & PlanCraft drops $-39.1\%$ to $-70.1\%$ vs.\ single agent & Serial DPI loss $\Delta I_j$ across lossy wire optics \\
\bottomrule
\end{tabular}
\caption{Empirical boundary conditions classified by exact vs.\ defect-indexed realization.}
\label{tab:p7-empirical}
\end{table}

Whenever a biological or cybernetic motif enforces an exact interface invariant ($\delta_k(\Phi) = 0$) or
operates below its eigenform contraction threshold ($\delta_{\mathrm{dyn}} < \gamma$), it delivers a
substrate-independent free lunch; whenever its guarantee relies on stochastic independence, lossless
serial channels, or embedding geometry, degradation follows $\vec{\delta}_\Phi$ quantitatively.

\section{Discussion, Philosophical Scope, and Conclusion}\label{sec:p7-discussion}

\subsection{What Category Theory Adds to \emph{Ingressing Minds}}

Formalizing Levin's thesis~\cite{levin2026ingressing} in Applied Category Theory resolves four foundational
ambiguities:
\begin{enumerate}[leftmargin=*]
\item \textbf{Type-safe pattern semantics without mysticism:} Lawvere functorial semantics separates the
free traced symmetric monoidal syntax $\mathbf{Syn}(D)$ and replayable obligations of
$\mathcal{P} = (D, \mathcal{A}, \mathcal{K})$ from concrete traced substrate categories
$(\mathcal{S}_{\mathsf{Nat}}, \otimes, I, \mathrm{Tr})$, $(\mathcal{S}_{\mathsf{Art}}, \otimes, I, \mathrm{Tr})$,
and $(\mathcal{S}_{\mathsf{Hyb}}, \otimes, I, \mathrm{Tr})$, while Theorem~\ref{thm:p7-eigenform} proves
when macro-scale eigenforms persist across micro-state degeneracy and when they suffer critical breakdown
($\delta_{\mathrm{dyn}} \ge \gamma$).
\item \textbf{Unselected bottom-up ingression without Putnam--Searle triviality:} Framing ingression via
the counterfactually compatible $\varepsilon$-fiber $\mathrm{Fib}_\varepsilon(X)$ over an unprogrammed
assembly $X$ explains how synthetic biobots and minimal algorithms acquire coherent ``free-lunch''
invariants without prior evolutionary selection---while blocking post-hoc state-relabeling
triviality~\cite{putnam1988representation,searle1992rediscovery} and capturing bi-directional interaction
between physical modification ($X \mapsto X'$) and trajectory confinement inside pulled-back eigenform tubes.
\item \textbf{Falsifiable defect bounds:} Replacing an overloaded qualitative analogy with axiom-indexed
defect profiles $\vec{\delta}_\Phi \in \mathbb{R}_{\ge 0}^{\mathcal{A}}$ cleanly distinguishes Markov
fan-out/latent-prior coupling ($\rho$), serial DPI handoff loss ($\Delta I$), and readout compression
($\delta_{\mathrm{emb}}$), predicting failure boundaries prior to deployment.
\item \textbf{Interface minimalism:} Grounding bio-inspired engineering in Pattern Spaces, Realization
Functors, Full Cognitive Light Cones $\mathbf{LC}_i = (\mathrm{LC}_i^{\mathrm{ep}}, \mathrm{LC}_i^{\mathrm{tel}})$,
and Ingression Fibers replaces cellular organelle roleplay with verifiable mathematical structure.
\end{enumerate}

\subsection{Methodological Structuralism and Future Engagement with Non-Physicalist Consciousness}\label{sec:p7-consciousness-note}

A major part of Levin~\cite{levin2026ingressing} extends beyond structural organization to propose a
non-physicalist ontology of \emph{mind and phenomenal consciousness}---arguing that high-agency patterns in
Platonic space encompass genuine kinds of minds (and potentially subjective experience) ingressing into
natural, synthetic, and hybrid embodiments, with direct ethical implications for diverse intelligence.

In this work we intentionally adopted \emph{methodological structuralism}: every definition and theorem
above concerns third-person observable interfaces, coalgebraic transitions, epistemic partitions,
homeostatic eigenforms, and verifiable certificates, remaining agnostic about phenomenal experience
(qualia). That boundary is a deliberate staging choice rather than a dismissal of Levin's broader
philosophical program. Three exact interfaces are reserved for dedicated follow-up inquiry:
\begin{itemize}[leftmargin=*]
\item \textbf{First-person perspective and observer-relative fibers:} Investigating whether internal
epistemic equivalence classes $\sim_i^{(V_i, t_r)}$ and observer-indexed ingression fibers
$\mathrm{Fib}_\varepsilon(X)$ can connect rigorously to formal models of subjective perspective (such as
topos-theoretic or Whiteheadian process accounts of ingression) without conflating behavioral competence
with sentience.
\item \textbf{Gradations from static invariants to teleological agency:} Levin situates mathematical
identities and active cognitive agents along a single continuum; Theorem~\ref{thm:p7-eigenform} and
Definition~\ref{def:p7-lightcone} suggest indexing that continuum by $(\mathrm{LC}_i^{\mathrm{ep}}, \mathrm{LC}_i^{\mathrm{tel}})$
(separating $k_i = 0$ passive invariants from self-maintaining eigenforms with expanding epistemic and
homeostatic horizons), a program requiring deeper mathematical characterization.
\item \textbf{Normative and ethical criteria for hybrid embodiments:} Determining what structural or
teleological thresholds---if any---carry moral weight as bio-digital and synthetic systems realize wider,
self-correcting cognitive light cones.
\end{itemize}

\subsection{Conclusion}

By formalizing pattern spaces over free traced symmetric monoidal categories with replayable obligations
and coalgebraic eigenforms, embodiments as defect-indexed traced symmetric monoidal functors across
$\mathcal{S}_{\mathsf{Nat}}$, $\mathcal{S}_{\mathsf{Art}}$, and $\mathcal{S}_{\mathsf{Hyb}}$, cognitive
light cones as coupled bi-temporal epistemic and homeostatic horizons, and bottom-up ingression alongside
polycomputing as counterfactually compatible $\varepsilon$-fibers, we supply a rigorous category-theoretic
calculus for the structural core of Levin's \emph{Ingressing Minds}~\cite{levin2026ingressing}. The
resulting framework unifies theoretical biology, applied category theory, and agent harness engineering
under one parsimonious foundation---exact where invariants hold, quantitative where substrates degrade,
and explicitly structured for future philosophical inquiry into diverse minds.

\bibliographystyle{plain}
\bibliography{../references}

\end{document}